\documentclass[11pt]{article}
\usepackage[T1]{fontenc}
\usepackage{lmodern}
\usepackage{microtype}
\usepackage{amsmath,amssymb}
\usepackage{graphicx}
\usepackage{booktabs}
\usepackage{array}
\usepackage{xcolor}
\usepackage[font=small,labelfont=bf]{caption}
\usepackage[margin=1in]{geometry}
\usepackage{setspace}
\usepackage[colorlinks=true,allcolors=blue!55!black]{hyperref}
\newcommand{\alttext}[1]{\par\smallskip{\footnotesize\raggedright\textit{Alt text:} #1\par}}

\title{Do learned ICU treatment policies improve on a uniform rule? An evaluation of 21 analyses in two databases}
\author{Ali Parsaee, MS\textsuperscript{1,*} and Tina Sami, BN\textsuperscript{2,*}\\[4pt]
{\small \textsuperscript{1}University of Alberta, Edmonton, Canada; \textsuperscript{2}University of Calgary, Calgary, Canada}\\[2pt]
{\small \textsuperscript{*}These authors contributed equally to this work.}}
\date{}

\begin{document}
{\setstretch{1.0}\maketitle}
\vspace{-0.7cm}

\begin{flushleft}
\noindent\textbf{Corresponding author:} Ali Parsaee, MS; aparsaee99@gmail.com\par
\end{flushleft}
\clearpage

\begin{spacing}{1.2}
\begin{abstract}
\noindent\textbf{Objective:} To measure the benefit personalization adds when a machine-learned intensive care unit (ICU) treatment policy is compared with a uniform rule giving every patient the same treatment.

\noindent\textbf{Materials and Methods:} We emulated 18 target-trial designs of ICU decisions in MIMIC-IV and eICU (21 analyses, mostly mortality). In held-out patients, cross-fitted augmented inverse probability weighting estimated (1) the uniform rule's benefit over observed care (uniform-rule benefit) and (2) the further benefit of personalizing (personalization benefit), in absolute percentage points. We reviewed each design's timing and treatment records and tested the evaluation on joke ratings, a positive control where every user rated both options, so the true personalization benefit is known.

\noindent\textbf{Results:} The uniform-rule benefit had a 95\% lower bound above zero in 7/21 analyses, versus 0/21 for personalization (medians $+0.40$ and $-0.27$). In the six designs that passed review, the bounds ruled out personalization benefits above 1.1 to 3.5 points. Only 23\% of early MIMIC-IV antibiotic orders had an administration record. Starting follow-up at eligibility removed both transfusion findings; vasopressin and three insulin findings depended on handling of ICU departure. The evaluation demonstrated a known 4.49-point personalization benefit in 200/200 joke-rating trials and a 1.25-point benefit in 7/200.

\noindent\textbf{Discussion:} Personalization added no demonstrated benefit; all seven improvements over observed care came from uniform rules, six in designs with record or timing problems.

\noindent\textbf{Conclusion:} Evaluations of learned treatment policies should report both benefits on held-out patients, the smallest benefit the evaluation can detect, and how completely treatment was recorded.
\end{abstract}
\end{spacing}
\clearpage

\section{Background and significance}

Machine learning is increasingly used to learn treatment policies for intensive care unit
(ICU) patients from electronic health records \cite{Komorowski2018,Otten2024RL}. A
treatment policy is a rule that recommends a treatment for each patient, based on that
patient's recorded data. Studies of learned policies often report that patients would
have had better outcomes if the policy had been followed instead of the care they
actually received, which we call observed care \cite{Komorowski2018,Otten2024RL}.

Consider a policy that recommends earlier antibiotics. It could appear to improve on observed care simply by recommending earlier treatment for everyone. That improvement would be real, but it would not need machine learning: a protocol that assigns one option to every patient would deliver it. We refer to such protocols as \emph{uniform rules} (static treatment regimes in the causal-inference literature). Personalization adds value only when the preferred treatment differs across patients, which is called qualitative treatment effect heterogeneity \cite{GailSimon1985}. The size of a treatment effect can vary even when the same option is preferable for everyone \cite{Basu2007EVIC}. The better uniform rule is therefore the right comparison for a learned policy. Improvements over observed care also need scrutiny of their own, because confounding by indication, immortal time and incomplete treatment records can each make observed care look worse than it was \cite{Hernan2016Immortal}.

Statistical methods for this comparison are established but rarely applied together. They estimate a policy's performance from
observational data \cite{Robins1994AIPW,Dudik2011,AtheyWager2021}, evaluate personalized
rules in randomized trials \cite{ImaiLi2023}, and test personalization against the best
single treatment \cite{LiBrunskill2026}. Critiques of learned ICU policies have shown that
simple policies can match them, and that their reported benefits depend on how the records
are used and how the policies are evaluated \cite{Gottesman2018,Jeter2021,Luo2024Position}.
Prior studies of learned ICU policies rarely distinguish benefit attributable to personalization from benefit that a uniform rule would also achieve \cite{Jeter2021,Luo2024Position}. We evaluated both sources of benefit in the same patients across two ICU databases, tested the evaluation framework in settings with known ground truth, and examined how design and data quality influenced apparent policy benefit.

\section{Objective}

This study aimed to (1) measure, in 21 analyses of ICU treatment decisions, how much of
each learned policy's benefit over observed care a uniform rule would also achieve, and
how much personalization added; (2) test whether the evaluation detects a personalization
benefit when one truly exists; and (3) identify problems in the study designs and records
that can produce an apparent benefit.

\section{Materials and methods}

\subsection{Study design and data}

We used target trial emulation, which imitates a randomized trial with observational
health records, to evaluate treatment policies \cite{Hernan2016TargetTrial,Hernan2016Immortal,Cashin2025TARGET}. For each
treatment question, we first specified the trial we wanted to emulate, including who is
eligible, which two treatment strategies are compared, when follow-up starts and which
outcome is measured. We then imitated that trial with the records. We call one such
specification a \emph{design}. Each design compared two options for one ICU decision, for
example, starting antibiotics within 3 hours of a blood culture or later.

We used two public ICU databases: MIMIC-IV, from one hospital in Boston
\cite{Johnson2023MIMICIV,Johnson2024MIMICIVdata,Pollard2026PhysioNet}, and the eICU Collaborative Research Database (eICU), from 208 US
hospitals \cite{Pollard2018eICU,Pollard2019eICUdata}. We analyzed 18 designs (Table~\ref{tab:analyses}). Three designs were analyzed with two outcomes each, giving 21
analyses. Outcomes were coded such that lower risk indicated better clinical outcomes. Nineteen analyses
measured mortality: death within 28 days in MIMIC-IV (with one in-hospital analysis) and
death before hospital discharge in eICU. Two eICU analyses used a combined outcome (death or
severe hypoglycemia; venous thromboembolism or major bleeding), reported separately because
the periods and components differ (Supplementary Section~S2). MIMIC-IV analyses used each patient's first ICU stay, and eICU
analyses used the first unit stay of each admission. Every design was an initiation
decision or a choice at time zero. Predictors, measured before eligibility except in one excluded design, included demographics,
unit or admission characteristics, vital signs, laboratory values and design-specific
variables. Supplementary Section~S1 gives the notation, assumptions, estimators and reason for each
analysis choice, and Section~S2 gives each design's clinical background, target trial,
review and result. Table~\ref{tab:terms} defines the
terms we use throughout.

\begin{table}[htbp]\centering\small\renewcommand{\arraystretch}{1.2}
\caption{Terms used in this paper.}
\label{tab:terms}\begin{tabular}{>{\raggedright\arraybackslash}p{4.3cm}>{\raggedright\arraybackslash}p{10.4cm}}
\toprule
Term & Meaning \\
\midrule
\multicolumn{2}{@{}l}{\textit{What is compared}} \\
Observed care & The treatment patients actually received. \\
Learned policy & A machine-learned rule that picks one of two treatments for each patient. \\
Uniform rule & The same treatment for every eligible patient. \\
Uniform choice & The uniform rule with the lower risk in the development half. \\
\addlinespace \multicolumn{2}{@{}l}{\textit{The two benefits}} \\
Uniform-rule benefit & Risk under observed care minus risk under the uniform choice. \\
Personalization benefit & Risk under the uniform choice minus risk under the learned policy. \\
Points & Percentage points of absolute risk; positive means a lower risk. \\
\addlinespace \multicolumn{2}{@{}l}{\textit{Design and inference}} \\
Grace period & The window after eligibility in which a start counts as treated. \\
Development and evaluation halves & Random halves: one to learn the policy and uniform choice, one to evaluate them. \\
Supported patient & Similar patients received both treatments (probability 0.1 to 0.9). \\
95\% bounds & Medians of the 99\% limits from five repetitions; a benefit is demonstrated when the lower bound is above zero. \\
Retained and flagged designs & Passed the design review, or had a problem that limits interpretation. \\
\bottomrule
\end{tabular}

\end{table}

\begin{table}[p]\centering\footnotesize\setlength{\tabcolsep}{3pt}\renewcommand{\arraystretch}{0.85}\captionsetup{font=footnotesize}
\caption{The 21 analyses, grouped by the result of the design review. Six of the seven analyses with
a demonstrated uniform-rule benefit came from flagged designs (Redesign, Excluded,
Withdrawn), which had a problem in their records or construction that limits
interpretation. M: MIMIC-IV (1 hospital); E: eICU (108 to 201 hospitals). Patients: eligible
at the start of follow-up. Treated: the share receiving the first-named option. Bars are
scaled to 25,000 patients, 80\% treated and 40\% outcome rate. Uniform-rule benefit shown:
95\% lower bound above zero. Rows follow Figure~\ref{fig:comparator}. Hb 9: hemoglobin
at or below 9 g/dL; RRT: renal replacement therapy; MI: myocardial infarction; VTE: venous
thromboembolism; hypoglycemia: severe hypoglycemia; pip-tazo: piperacillin-tazobactam. Supplementary Section~S2 gives the
evidence for each design.}
\label{tab:analyses}\definecolor{t2ret}{HTML}{2F6DB5}\definecolor{t2red}{HTML}{D4900B}\definecolor{t2exc}{HTML}{8A8F91}\definecolor{t2wd}{HTML}{B8382D}
\providecommand{\databar}[3]{\hspace{3pt}\textcolor{black!10}{\rule[-0.15ex]{#3}{1.25ex}}\hspace{-#3}\textcolor{#2}{\rule[-0.15ex]{#1}{1.25ex}}\hspace{\dimexpr#3-#1\relax}}
\providecommand{\hd}[2]{\begin{tabular}[b]{@{}c@{}}#1\\#2\end{tabular}}
\begin{tabular}{@{}>{\raggedright\arraybackslash}p{4.35cm}rrrc>{\raggedright\arraybackslash}p{5.1cm}@{}}
\toprule
Analysis, outcome and data & Patients & \hd{Treated}{(\%)} & \hd{Outcome}{rate (\%)} & \hd{Uniform-rule}{benefit shown} & Main finding of the review \\
\midrule
\multicolumn{6}{@{}l}{\textcolor{t2ret}{\rule{0.7ex}{1.5ex}}\enspace\textbf{Retained}\enspace\textcolor{black!55}{6 designs, 6 analyses}} \\
Dopamine vs norepinephrine\newline\textcolor{black!55}{Hospital death · E} & 15,216\databar{0.280cm}{t2ret}{0.46cm} & 15.4\databar{0.089cm}{t2ret}{0.46cm} & 26.5\databar{0.305cm}{t2ret}{0.46cm} & \textcolor{black!45}{No} & Two active drugs; no grace period \\
Phenylephrine vs norepinephrine\newline\textcolor{black!55}{Hospital death · E} & 15,899\databar{0.293cm}{t2ret}{0.46cm} & 19.5\databar{0.112cm}{t2ret}{0.46cm} & 26.4\databar{0.304cm}{t2ret}{0.46cm} & \textcolor{black!45}{No} & Two active drugs; no grace period \\
Antibiotics, redesigned\newline\textcolor{black!55}{28-day death · M} & 5,209\databar{0.096cm}{t2ret}{0.46cm} & 12.3\databar{0.071cm}{t2ret}{0.46cm} & 22.5\databar{0.259cm}{t2ret}{0.46cm} & \textcolor{black!45}{No} & Redesigned after withdrawal; exploratory \\
Cefepime vs pip-tazo\newline\textcolor{black!55}{28-day death · M} & 9,418\databar{0.173cm}{t2ret}{0.46cm} & 58.4\databar{0.336cm}{t2ret}{0.46cm} & 27.7\databar{0.319cm}{t2ret}{0.46cm} & \textcolor{black!45}{No} & Two active drugs; no grace period \\
Propofol vs dexmedetomidine\newline\textcolor{black!55}{Hospital death · E} & 13,612\databar{0.250cm}{t2ret}{0.46cm} & 77.7\databar{0.447cm}{t2ret}{0.46cm} & 16.4\databar{0.189cm}{t2ret}{0.46cm} & \colorbox{t2ret!18}{\textbf{Yes}} & Two active drugs; no grace period \\
Pantoprazole vs famotidine\newline\textcolor{black!55}{28-day death · M} & 15,385\databar{0.283cm}{t2ret}{0.46cm} & 40.9\databar{0.235cm}{t2ret}{0.46cm} & 17.5\databar{0.201cm}{t2ret}{0.46cm} & \textcolor{black!45}{No} & Two active drugs; no grace period \\
\addlinespace[2pt] \multicolumn{6}{@{}l}{\textcolor{t2red}{\rule{0.7ex}{1.5ex}}\enspace\textbf{Redesign}\enspace\textcolor{black!55}{5 designs, 7 analyses}} \\
Transfusion, Hb 9\newline\textcolor{black!55}{28-day death · M} & 16,976\databar{0.312cm}{t2red}{0.46cm} & 33.9\databar{0.195cm}{t2red}{0.46cm} & 17.8\databar{0.205cm}{t2red}{0.46cm} & \colorbox{t2red!18}{\textbf{Yes}} & Unequal losses before follow-up; the question is a threshold strategy over time \\
Transfusion, Hb 9\newline\textcolor{black!55}{Hospital death · M} & 16,976\databar{0.312cm}{t2red}{0.46cm} & 33.9\databar{0.195cm}{t2red}{0.46cm} & 14.8\databar{0.170cm}{t2red}{0.46cm} & \colorbox{t2red!18}{\textbf{Yes}} & Same design as the row above \\
Transfusion in MI\newline\textcolor{black!55}{28-day death · M} & 1,971\databar{0.036cm}{t2red}{0.46cm} & 21.9\databar{0.126cm}{t2red}{0.46cm} & 21.5\databar{0.247cm}{t2red}{0.46cm} & \textcolor{black!45}{No} & The question is a threshold strategy; unequal losses before follow-up \\
Transfusion, Hb 9\newline\textcolor{black!55}{Hospital death · E} & 24,987\databar{0.460cm}{t2red}{0.46cm} & 19.3\databar{0.111cm}{t2red}{0.46cm} & 13.7\databar{0.158cm}{t2red}{0.46cm} & \textcolor{black!45}{No} & Unequal losses before follow-up \\
Insulin, glucose 180\newline\textcolor{black!55}{Hospital death · E} & 24,778\databar{0.456cm}{t2red}{0.46cm} & 9.8\databar{0.056cm}{t2red}{0.46cm} & 15.5\databar{0.178cm}{t2red}{0.46cm} & \colorbox{t2red!18}{\textbf{Yes}} & Unequal losses before follow-up \\
Insulin, glucose 250\newline\textcolor{black!55}{Death or hypoglycemia · E} & 9,897\databar{0.182cm}{t2red}{0.46cm} & 15.7\databar{0.090cm}{t2red}{0.46cm} & 20.7\databar{0.238cm}{t2red}{0.46cm} & \colorbox{t2red!18}{\textbf{Yes}} & Built in the same way as the glucose-180 design \\
Insulin, glucose 250\newline\textcolor{black!55}{Hospital death · E} & 9,897\databar{0.182cm}{t2red}{0.46cm} & 15.7\databar{0.090cm}{t2red}{0.46cm} & 17.0\databar{0.196cm}{t2red}{0.46cm} & \colorbox{t2red!18}{\textbf{Yes}} & Same design as the row above \\
\addlinespace[2pt] \multicolumn{6}{@{}l}{\textcolor{t2exc}{\rule{0.7ex}{1.5ex}}\enspace\textbf{Excluded}\enspace\textcolor{black!55}{6 designs, 7 analyses}} \\
Vasopressor timing\newline\textcolor{black!55}{28-day death · M} & 6,626\databar{0.122cm}{t2exc}{0.46cm} & 6.0\databar{0.035cm}{t2exc}{0.46cm} & 25.9\databar{0.298cm}{t2exc}{0.46cm} & \textcolor{black!45}{No} & Follow-up starts before the decision; few comparable patients \\
RRT timing\newline\textcolor{black!55}{28-day death · M} & 1,809\databar{0.033cm}{t2exc}{0.46cm} & 4.1\databar{0.024cm}{t2exc}{0.46cm} & 40.0\databar{0.460cm}{t2exc}{0.46cm} & \textcolor{black!45}{No} & Few treated patients; urgent reasons to start not recorded \\
Hydrocortisone\newline\textcolor{black!55}{28-day death · M} & 5,939\databar{0.109cm}{t2exc}{0.46cm} & 2.3\databar{0.013cm}{t2exc}{0.46cm} & 31.7\databar{0.365cm}{t2exc}{0.46cm} & \textcolor{black!45}{No} & Few treated patients; an eligibility measure depends on treatment \\
Add vasopressin\newline\textcolor{black!55}{Hospital death · E} & 11,776\databar{0.217cm}{t2exc}{0.46cm} & 15.1\databar{0.087cm}{t2exc}{0.46cm} & 23.6\databar{0.271cm}{t2exc}{0.46cm} & \colorbox{t2exc!18}{\textbf{Yes}} & Unequal losses before follow-up; norepinephrine dose poorly recorded \\
Corticosteroids\newline\textcolor{black!55}{Hospital death · E} & 15,232\databar{0.280cm}{t2exc}{0.46cm} & 2.6\databar{0.015cm}{t2exc}{0.46cm} & 21.3\databar{0.245cm}{t2exc}{0.46cm} & \textcolor{black!45}{No} & Few comparable patients; some predictors recorded after treatment \\
Enoxaparin\newline\textcolor{black!55}{VTE or major bleeding · E} & 14,164\databar{0.261cm}{t2exc}{0.46cm} & 1.5\databar{0.009cm}{t2exc}{0.46cm} & 8.0\databar{0.092cm}{t2exc}{0.46cm} & \textcolor{black!45}{No} & Extraction found far fewer treated patients than expected \\
Enoxaparin\newline\textcolor{black!55}{Hospital death · E} & 14,164\databar{0.261cm}{t2exc}{0.46cm} & 1.5\databar{0.009cm}{t2exc}{0.46cm} & 4.3\databar{0.049cm}{t2exc}{0.46cm} & \textcolor{black!45}{No} & Same design as the row above \\
\addlinespace[2pt] \multicolumn{6}{@{}l}{\textcolor{t2wd}{\rule{0.7ex}{1.5ex}}\enspace\textbf{Withdrawn}\enspace\textcolor{black!55}{1 design, 1 analysis}} \\
Antibiotics, original\newline\textcolor{black!55}{28-day death · M} & 12,161\databar{0.224cm}{t2wd}{0.46cm} & 9.4\databar{0.054cm}{t2wd}{0.46cm} & 23.1\databar{0.266cm}{t2wd}{0.46cm} & \textcolor{black!45}{No} & Many doses missing from the records \\
\bottomrule
\end{tabular}

\end{table}

\subsection{Learning the policy}

For each analysis, we randomly divided the patients into a development half and an
evaluation half, so that each policy was judged on patients it had not seen. In eICU, all patients from one hospital were placed
in the same half, because patients in one hospital resemble each other; in MIMIC-IV, both
halves had the same share of treated patients. We used the development half to fit the treatment policy and select the uniform rule. Two gradient-boosting models predicted
each patient's risk of the outcome under each of the two treatments \cite{Kunzel2019}, and
the learned policy recommended the treatment with the lower predicted risk. We chose
gradient boosting because it captures non-linear effects and interactions in clinical data
without requiring them to be prespecified, and other learners gave similar results (Sensitivity
analyses). All models used default settings, fixed in advance, because tuning on the same
data could bias the evaluation. The
\emph{uniform choice} was the uniform rule with the lower estimated risk in the development
half. A logistic regression model estimated each patient's probability of receiving each
treatment. The policy could recommend a treatment different from the uniform choice only
for \emph{supported} patients, whose estimated probability was between 0.1 and 0.9. For
these patients, similar patients received both treatments in practice, allowing the data to
compare the two \cite{Laroche2019SPIBB}. The range 0.1 to 0.9 is a common rule for adequate overlap \cite{Crump2009Overlap}. For all other patients the policy recommended the uniform choice.
Missing predictor values were imputed with medians, and extreme values capped at the
1st and 99th percentiles, once for the whole cohort before the division; this step did not
use outcomes.

\subsection{Estimating the two benefits}

\begin{figure}[htbp]\centering
\includegraphics[width=0.95\textwidth]{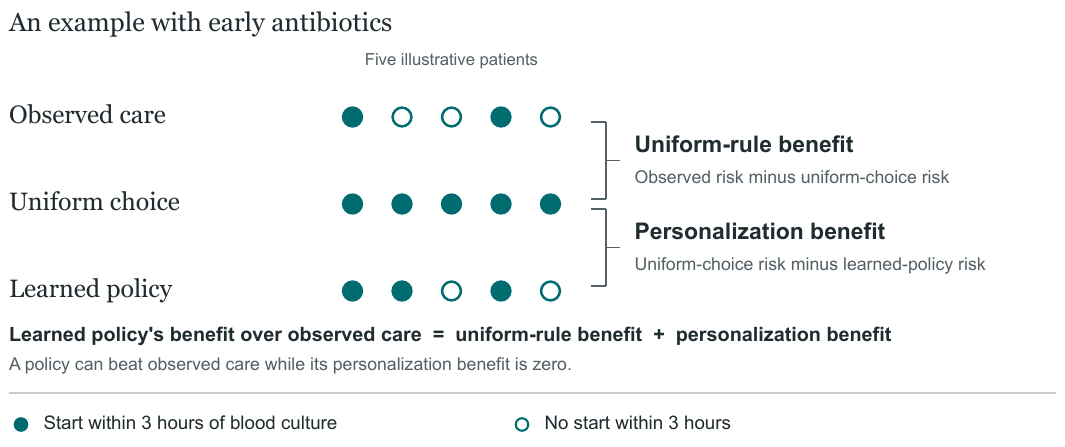}
\caption{Two comparisons for the same patients. Each column follows one illustrative
patient under three treatment strategies; in this example, the uniform choice is early
antibiotics, and the learned policy assigns two of the five patients to no early start. The
uniform-rule benefit compares observed care with the uniform choice, and the personalization
benefit compares the uniform choice with the learned policy; together they make up the learned policy's benefit over observed care. The uniform choice and the
policy were selected on development patients, and both benefits were estimated on the same
held-out patients. The assignments are schematic.}
\alttext{Schematic with three rows of five circles, one row each for observed care, the uniform choice and the learned policy. Filled circles mean antibiotics started within 3 hours and open circles mean no early start. Observed care starts 2 of the 5 patients, the uniform choice starts all 5, and the learned policy starts 3. Brackets label the uniform-rule benefit (observed care versus the uniform choice) and the personalization benefit (the uniform choice versus the learned policy), and a line below states that the learned policy's benefit over observed care equals the sum of the two.}
\label{fig:benefit-map}
\end{figure}

For each analysis, we estimated two benefits on the evaluation half, in percentage points
(points) of absolute risk:
\begin{itemize}
\item The \emph{uniform-rule benefit}: the observed risk minus the estimated risk if every
patient had received the uniform choice.
\item The \emph{personalization benefit}: the estimated risk under the uniform choice minus
the estimated risk under the learned policy.
\end{itemize}
Within each repetition, the two benefits sum to the learned policy's benefit over observed care
(Figure~\ref{fig:benefit-map}). A
policy can therefore appear much better than observed care while its personalization
benefit is zero. The personalization benefit was the primary outcome of this study.

We estimated the risks with augmented inverse probability weighting (AIPW)
\cite{Robins1994AIPW}. AIPW combines a model of which patients received treatment, here
logistic regression, with models of patient outcomes, here gradient boosting. Under the assumptions needed for a causal comparison, including adequate treatment overlap and adjustment for confounding, either model can provide the basis for a consistent estimate if correctly specified. We used 5-fold cross-fitting, so that each patient's estimate came from models
fitted on other patients. Estimated treatment probabilities were limited to the range 0.02
to 0.98 to prevent extreme weights.

Because a single random division can change a result by chance, we repeated the division
five times. For each repetition, we computed a 99\% confidence interval. We report the
median of the five lower limits and the median of the five upper limits as 95\% bounds. If
each repetition's interval is valid, these bounds contain the median of the five true
benefits with probability at least 95\%, and the repetitions do not need to be independent
(Supplementary Section~S1). In eICU, cross-fitting folds and standard errors accounted for clustering by hospital. In simulated datasets without hidden confounding, these bounds contained their target in 100\% (Supplementary Section~S5). A benefit was demonstrated when its lower bound
was above zero. This is our test of statistical significance: if the bounds are valid, a
lower bound above zero occurs in at most 5\% of analyses whose true benefit is zero or
less. A personalization benefit can be negative, when the policy does worse than
the uniform choice. We used 1 point of absolute risk, one outcome prevented per 100 patients, as a benchmark
for clinical importance:
an analysis ruled out a benefit of 1 point or more when its upper bound was below 1.

\subsection{Tests with known answers}

In ICU records, each patient receives only one treatment option, so the true personalization benefit cannot be observed directly. We therefore tested the evaluation in a setting where outcomes under both options were known and the true personalization benefit could be calculated exactly.

The main test used real joke-rating data in which every user rated both of two jokes
\cite{Goldberg2001Eigentaste}. The outcome was whether the
user rated the joke funny, and the users' ratings of other jokes served as predictors. We
chose the pair of jokes with the largest learnable benefit in a separate half of the users,
so that a real benefit existed. We then simulated 200 randomized trials of 12,419 users:
each user was assigned one joke at random, and the evaluation saw only the rating of that
joke. We repeated the trials with the predictors randomly shuffled, so that no
personalization was possible. This design makes the test a positive control: it asks
whether the evaluation finds a benefit that is known to exist.

We also simulated data with no effect, the same effect for every patient, or a
personalized effect of 2, 4 or 8 points, with treatment either balanced or rare and
clustered in hospitals (Supplementary Section~S5).

\subsection{Design review}

After the analyses, we reviewed each design for problems known to bias trial emulations
\cite{Hernan2016Immortal,Maringe2020CCW,Cashin2025TARGET,Lee2026EHRQuality}. We checked
whether eligibility, treatment and the start of follow-up were aligned in time, whether
treatment was reliably recorded, and whether the compared patients were comparable. The
investigators, who knew the estimates, classified each design (Table~\ref{tab:analyses}):
retained if no problem limited interpretation, needing redesign if every such problem could
be addressed by a different specification using the same records, excluded if a problem lay
in the records themselves or the policy proposed unsupported changes for more than 25\% of patients, or withdrawn if the
extraction did not implement the design. The first 15 designs left three retained designs,
two of which were choices between two active drugs started at the same moment. To test whether the result held in more designs of this kind, we added three
after the main analyses: cefepime versus piperacillin-tazobactam \cite{Qian2023ACORN},
propofol versus dexmedetomidine \cite{Hughes2021MENDS2} and intravenous pantoprazole versus
famotidine \cite{Young2020PEPTIC}. A protocol written and fingerprinted before any cohort
was built fixed their specification, a feasibility check that used no outcomes, and our
commitment to report all three whatever their results. A clinical co-author who had seen no
estimates classified them
(Supplementary Section~S2).

We evaluated two potential sources of bias directly in the records. First, in MIMIC-IV, an antibiotic order
should be followed by a record that the dose was given, in the electronic medication
administration record (eMAR); we measured the share of orders with such a record, by the
year band that MIMIC-IV assigns to each patient. eICU has no separate administration
record, so this check was not possible there; instead, we counted how often the
norepinephrine dose could be converted to a weight-based rate. Second, several designs allowed treatment to start at any time during a window after eligibility,
called a grace period, and started follow-up at the end of the
window among patients still alive and in the ICU. For treated and untreated patients
separately, we counted how many died or left the ICU during the window and so never
entered the comparison. Because these counts include deaths, the check is not blind to the
outcome.

For the six grace-period analyses whose lower bound for the uniform-rule benefit exceeded zero, we started
follow-up at eligibility instead of at the end of the 24-hour grace period. We used cloning,
censoring and weighting to compare starting treatment within 24 hours with no start during
that window \cite{Maringe2020CCW}. Censoring weights came from logistic models of hourly
treatment start, using the same pre-eligibility covariates as the main analysis; changes
after eligibility were not modelled. The
primary analysis counted ICU departure before treatment as untreated, because the infusions
and transfusions studied are recorded only in the ICU. A sensitivity analysis instead
censored patients at departure and weighted for it. Bootstrap intervals resampled whole
hospitals in eICU. We repeated this analysis, with each design's own grace period, for the seven other
analyses with a grace period. This analysis re-estimated the uniform-rule benefit, not the personalization benefit
(Supplementary Section~S3).

\subsection{Sensitivity analyses}

We checked whether the conclusions depended on how the policy was learned, how the data
were prepared, arbitrary computational choices or how the bounds were computed
(Supplementary Section~S4). First, we replaced the two-model learner with a DR-learner,
which fits one model to doubly robust estimates of each patient's treatment effect
\cite{Kennedy2023DR}. Second, for the six retained designs, we fitted the median filling and
capping on each development half only, so that the evaluation half played no part in
preparing the data. Third, we reran all 21 analyses with four additional random seeds, and
evaluated five random row orders of identical data for the six retained designs. Fourth, we
repeated the comparison with two earlier versions of the evaluation, one using a
standard-error formula from double machine learning \cite{Chernozhukov2018DML}.

\section{Results}

\subsection{No analysis demonstrated a personalization benefit}

\begin{figure}[p]\centering
\includegraphics[width=\textwidth]{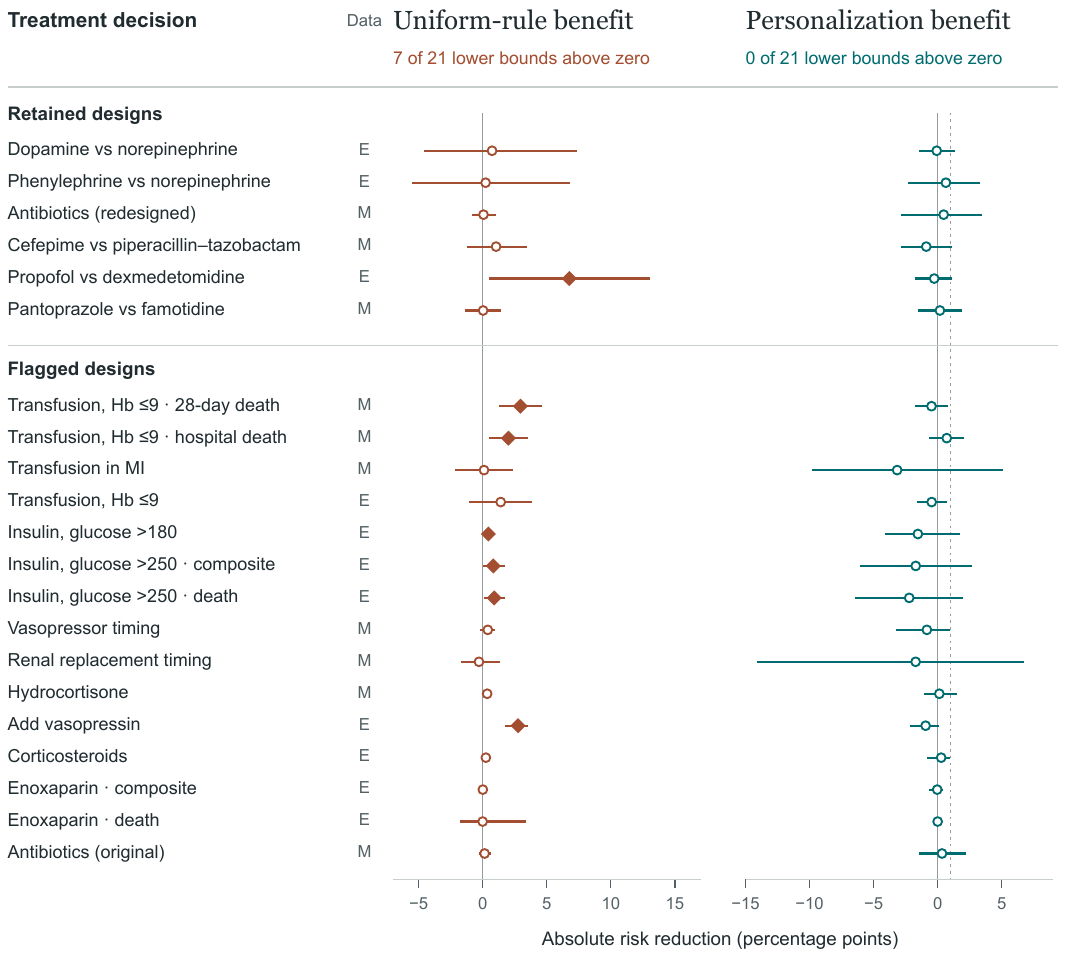}
\caption{Uniform-rule and personalization benefits in the 21 analyses. Points show
estimates and lines show 95\% bounds across five repetitions; filled diamonds mark lower
bounds above zero. Positive values favor the uniform choice over observed care (left) or
the learned policy over the uniform choice (right). The panels use equal units and
different displayed ranges. The dotted line marks the 1-point benchmark for
personalization. Rows follow Table~\ref{tab:analyses}. M: MIMIC-IV; E: eICU; Hb:
hemoglobin (g/dL); MI: myocardial infarction; glucose in mg/dL. The insulin composite is
death or severe hypoglycemia; the enoxaparin composite is venous thromboembolism or major
bleeding.}
\alttext{Two side-by-side dot-and-interval plots, one row per analysis (21 rows), with the six retained designs first. The left panel, the benefit of the uniform choice over observed care, shows seven intervals entirely above zero, six in flagged designs and one in the sedation design. The right panel, the benefit of the learned policy over the uniform choice, shows no interval entirely above zero; most estimates are near or below zero.}
\label{fig:comparator}
\end{figure}

The personalization benefit had a 95\% lower bound above zero in 0 of 21 analyses
(Table~\ref{tab:comparators}; Figure~\ref{fig:comparator}), and its median was $-0.27$
points. By contrast, in 7 of the 21 analyses, the uniform-rule benefit had a 95\% lower
bound above zero, and its median was $+0.40$ points. Fourteen of the 21 personalization
estimates were zero or below. No personalization upper bound was below zero, and in 7 of the
21 analyses, all in flagged designs, the upper bound was below 1 point, ruling out a
benefit of that size. The learned policies moved a median of 17.1\% of evaluation patients
away from the uniform choice (range 0.1\% to 47.9\%; Supplementary Section~S2). An
approximate minimum detectable benefit, computed from the width of each analysis's bounds,
had a median of 2.5 points across the 21 analyses and ranged from 1.9 to 4.2 points in the
six retained designs (Supplementary Section~S2).

\begin{table}[htbp]\centering\small
\caption{The two benefits across the 21 analyses. Uniform-rule benefit: observed risk minus
the estimated risk if every patient had received the uniform choice. Personalization
benefit: estimated risk under the uniform choice minus estimated risk under the learned
policy. Both were estimated on the same evaluation patients with the same fitted models and
uniform choice, with 95\% bounds. Supplementary Sections~S2 and S4 give every analysis and the earlier versions of this comparison.}
\label{tab:comparators}\resizebox{0.85\textwidth}{!}{\begin{tabular}{lrr}
\toprule
Across 21 analyses & Uniform-rule benefit & Personalization benefit \\
\midrule
95\% lower bound above zero & 7/21 & 0/21 \\
Positive estimate & 19/21 & 7/21 \\
Median estimate, points & $+0.40$ & $-0.27$ \\
Six retained designs: lower bound above zero & 1/6 & 0/6 \\
\bottomrule
\end{tabular}
}
\end{table}

Two earlier versions of the comparison, run on 18 analyses, found uniform-rule benefits in
7 and 9 analyses and personalization benefits in none (Supplementary Section~S4).

The six retained designs ruled out large personalization benefits
(Table~\ref{tab:retained}). Their personalization benefits ranged from $-0.89$ points for
cefepime versus piperacillin-tazobactam to $+0.64$ points for phenylephrine versus norepinephrine.
Every lower bound was below zero, so none was
statistically significant. Always giving dexmedetomidine had a uniform-rule
benefit of $+6.76$ points ($+0.49$, $+13.03$), above zero with two of four other seeds; a
randomized trial found no mortality difference \cite{Hughes2021MENDS2}.
Policies learned with gradient boosting or logistic regression likewise demonstrated no personalization benefit,
although the two often disagreed about which patients should change treatment
(Supplementary Section~S4).

\begin{table}[htbp]\centering\small
\caption{Personalization benefit in the six retained designs: risk of death under the
uniform choice minus risk under the learned policy, in percentage points, with 95\% bounds.
Unsupported change: the share of evaluation patients for whom the policy proposed a change
that was not supported; these patients received the uniform choice instead.}
\label{tab:retained}\resizebox{\textwidth}{!}{\begin{tabular}{lrrl}
\toprule
Design & Patients & Unsupported change (\% of patients) & Personalization benefit, points (95\% bounds) \\
\midrule
Dopamine vs norepinephrine & 15,216 & 18 & $-0.08$ ($-1.48$, $+1.36$) \\
Phenylephrine vs norepinephrine & 15,899 & 10 & $+0.64$ ($-2.31$, $+3.30$) \\
Antibiotics (redesigned) & 5,209 & 22 & $+0.47$ ($-2.89$, $+3.45$) \\
Cefepime vs piperacillin-tazobactam & 9,418 & 0 & $-0.89$ ($-2.90$, $+1.12$) \\
Propofol vs dexmedetomidine & 13,612 & 3 & $-0.27$ ($-1.79$, $+1.10$) \\
Pantoprazole vs famotidine & 15,385 & 2 & $+0.18$ ($-1.57$, $+1.92$) \\
\bottomrule
\end{tabular}
}
\end{table}

\subsection{The evaluation detected a 4.49-point personalization benefit in all 200 joke-rating trials}

In the joke-rating data, the true benefit of the learned policies averaged 4.49 points, and
the evaluation detected it in all 200 simulated trials. When the predictors were shuffled
so that no personalization was possible, it reported a benefit in none of 200 trials. Its
95\% bounds contained the true benefit in all 200 trials in every setting. With a smaller but real benefit of 1.25 points, it demonstrated the benefit in 7 of 200 trials.
In simulated datasets of 2,400 patients with an 8-point effect, the evaluation demonstrated a
personalization benefit in 98 of 100 datasets with balanced treatment and 76 of 100 with
rare treatment clustered by hospital. It never demonstrated a personalization benefit when
the effect was absent or the same for every patient (0 of 100 datasets each; Supplementary
Section~S5). Nineteen of the 21 ICU analyses had more than 2,400 patients. In observational subsets of
the International Stroke Trial \cite{IST1997,Sandercock2011ISTdb}, compared with its
randomized data \cite{Gentzel2021OSRCT}, the evaluation also found no personalization
benefit, matching the randomized result (Supplementary Section~S5).

\subsection{Measured record and timing problems shaped the uniform-rule findings}

Six of the seven uniform-rule benefits
with a lower bound above zero came from flagged designs. Of the 18 designs, 12 were
flagged: 1 withdrawn, 6 excluded and 5 marked for redesign (Table~\ref{tab:analyses}).

Incomplete treatment records were the first problem, and they had two separate causes.
The database was incomplete: in the earliest MIMIC-IV year band, only 23\% of
antibiotic orders had an eMAR record showing that the dose was given, compared with 83\% in
later years. Our original extraction was also wrong: it missed 75,715 infusion records
labelled ``Started''. Patients recorded as untreated might have been treated, so
we withdrew the original design. Correcting the extraction and excluding
patients with an antibiotic order in the first 3 hours but no record that it was given gave a
redesigned cohort of 5,209 patients, of whom 640 received antibiotics within 3 hours; this redesign was retained. In eICU, the norepinephrine dose that guides when to add vasopressin could be converted to a weight-based rate before that decision in only 45.2\% of stays, because 46.1\% of rates were recorded in mL/hour without a drug concentration.

Unequal losses before follow-up were the second problem. In designs with a 24-hour grace
period, 13\% to 37\% of all eligible patients died or left the ICU before follow-up began,
and the losses differed between treatment groups, a selection problem related to immortal
time \cite{Hernan2016Immortal}. In the MIMIC-IV transfusion design, 37.9\% of
untransfused patients were lost, compared with 11.6\% of transfused patients; in eICU, the
figures were 39.6\% and 17.3\%. When the compared groups lose different patients, a benefit
over observed care can reflect who remained rather than what the treatment did.

\begin{figure}[htbp]\centering
\includegraphics[width=\textwidth]{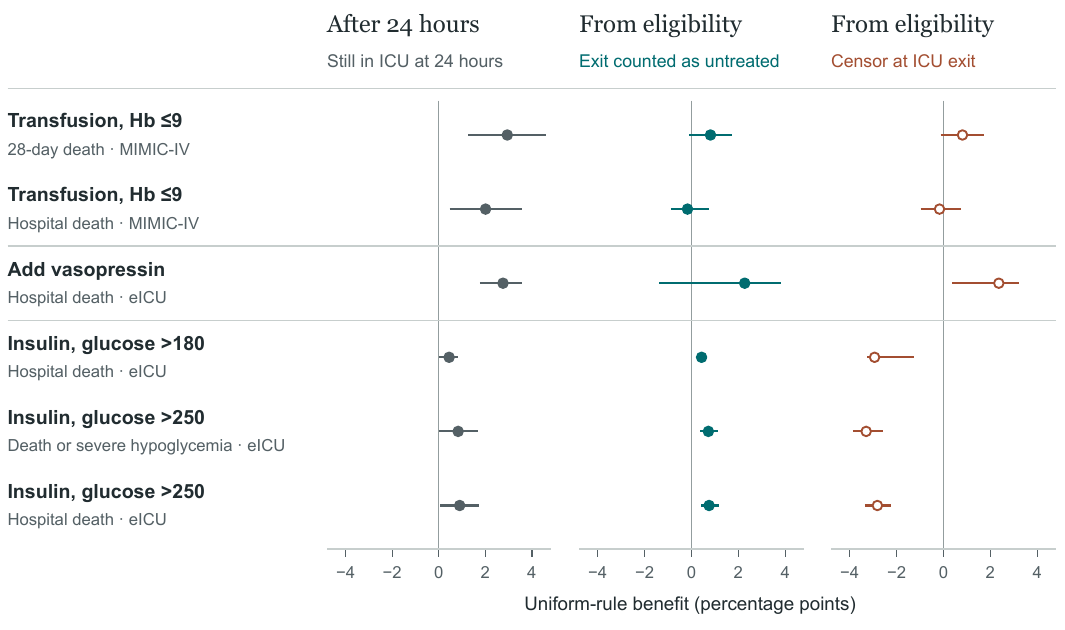}
\caption{Starting follow-up at eligibility changes the apparent uniform-rule benefit. The
six rows had a uniform-rule lower bound above zero in the main analysis, whose follow-up
began at the end of the 24-hour grace period (left). With follow-up from eligibility, the
primary analysis counts ICU departure before treatment as untreated (center); the three
insulin lower bounds remain above zero. Censoring at departure (right) reverses the insulin
estimates, although the censoring weights account for only 89\% to 90\% of these cohorts.
Lines show the original 95\% bounds (left) and 95\% bootstrap intervals (center and
right); the eICU bootstrap resampled hospitals. The two glucose-250 analyses share a
cohort.}
\alttext{Three side-by-side dot-and-interval panels, one row for each of the six analyses whose uniform-rule benefit was initially above zero: two MIMIC-IV transfusion analyses, eICU vasopressin and three eICU insulin analyses. In the left panel, with follow-up after the 24-hour grace period, all six intervals lie above zero. In the center panel, with follow-up from eligibility and ICU exit counted as untreated, the two transfusion intervals and the vasopressin interval include zero, while the three insulin intervals stay above zero. In the right panel, with ICU exit censored, the vasopressin interval lies above zero and the three insulin estimates fall below zero.}
\label{fig:ccw-sensitivity}
\end{figure}

Starting follow-up at eligibility eliminated the evidence for a transfusion benefit
(Figure~\ref{fig:ccw-sensitivity}). The uniform-rule benefit for 28-day transfusion
mortality fell from 2.94 to 0.81 points (95\% bootstrap interval $-0.09$ to 1.71), and for in-hospital
transfusion mortality from 2.01 to $-0.17$ points ($-0.88$ to 0.74). The vasopressin
finding was not robust: with departure counted as untreated, the estimate stayed near its
original size (2.27 points) but its interval included zero ($-1.38$ to 3.81); with
departures censored, it was 2.36 points (0.38 to 3.21). The three insulin analyses kept positive lower bounds under the primary
handling of ICU departure: 0.43 (0.26 to 0.65), 0.72 (0.38 to 1.15) and 0.75 (0.41 to 1.16)
points. When departures were censored instead, all three became negative, from $-2.82$ to
$-3.30$ points, but the censoring weights then summed to only 89\% to 90\% of the patients,
a sign that the censoring model fit poorly (Supplementary Section~S3). In the seven other
analyses with a grace period, intervals above zero appeared only in three excluded designs.

\subsection{Another learner, other seeds and other row orders never produced a personalization benefit}

The DR-learner produced the same qualitative result: no personalization lower bound exceeded zero in any
of 21 analyses with gradient boosting, or in the six retained designs with a random forest.
Across 84 reruns of the main procedure with four other seeds, and across
30 row orders of the retained designs, no lower bound was above zero either. Fitting the
filling and capping on each development half gave personalization benefits from $-1.25$ to
$+0.48$ points in the retained designs, again with every lower bound
below zero. An analysis's
estimate varied by a median of 0.76 points across the five seeds, highlighting the importance of interpreting point estimates
together with their bounds. The uniform choice was the same in all five repetitions in 14 of the 21 analyses
(Supplementary Section~S4).

\section{Discussion}

The principal finding is that, across 21 ICU analyses, learned treatment policies demonstrated no personalization benefit beyond the uniform choice, while seven analyses showed an apparent uniform-rule benefit. In the six retained designs, the evaluation ruled out personalization benefits larger than 1.1 to 3.5 points. Comparing a learned policy with observed care alone would have left these two contributions mixed together.

Several characteristics of ICU care and ICU records may explain why no personalization benefit appeared. First, clinicians act on information that the records never capture, such as how a patient looks at the bedside and how the patient is changing, so a policy learned from records cannot use it. Second, when a treatment is rare, few patients are supported and the policy can change treatment for only a small share of them. Third, detecting a difference in treatment effects between patients needs much more data than detecting an average effect \cite{Brookes2004Subgroup}.

The design review also showed that apparent uniform-rule benefits can arise from design and record limitations. For transfusion, starting follow-up at eligibility removed the benefit. For insulin and vasopressin, the result depended on how early ICU departure was handled. Four uniform
choices also conflicted with randomized evidence or guidelines: transfusion at hemoglobin 9 g/dL despite
trial support for restrictive transfusion \cite{Hebert1999TRICC}, dopamine over
norepinephrine despite more arrhythmias with dopamine \cite{DeBacker2010SOAP}, no
insulin infusion above 180 mg/dL unlike trial practice \cite{NICESUGAR2009}, which may
reflect confounding by indication, and
phenylephrine over norepinephrine in four of five repetitions, although guidelines
recommend norepinephrine first \cite{Evans2021SSC} (Supplementary Section~S2). Checking that each order has a matching administration record would catch this record problem in any study that uses these medication tables.

These findings agree with and extend earlier critiques of learned ICU treatment policies.
In a reanalysis of the AI Clinician for sepsis, a policy that gave no drugs appeared better
than clinicians in most evaluations \cite{Jeter2021}. Luo and colleagues found that simple
or random policies could match reinforcement-learning policies for sepsis, depending on how
they were evaluated \cite{Luo2024Position}. In septic shock, a learned vasopressor policy had an estimated mortality of 37.9\%, close to the 37.0\% of a uniform rule \cite{Zhang2026Vaso}. A systematic review found that ICU
reinforcement-learning studies claimed to beat clinicians using retrospective evaluations
at high risk of bias \cite{Otten2024RL}. Those studies learned sequences of decisions with reinforcement learning; we studied single decisions between two options, where the comparison with a uniform rule is direct. Like the recent test of Li and Brunskill
\cite{LiBrunskill2026}, our evaluation compares personalization with a uniform rule,
and it adds a review of each design. Our study extends this work in three ways. First, it separates uniform-rule and personalization benefits on the same held-out patients across 21 analyses in two ICU databases. Second, it quantifies both the personalization benefit the evaluation could reliably detect and the smaller benefits it would often miss. Third, it shows how apparent uniform-rule benefits change when follow-up begins at eligibility rather than after a grace period. Personalization itself remains promising: individualized oxygen targets learned from
randomized trial data, which remove unrecorded reasons for treatment, showed possible
benefit for ventilated patients \cite{Buell2024Oxygen}.

\subsection{Implications for evaluating learned treatment policies}

We recommend that studies claiming that a learned treatment policy provides a personalization
benefit, particularly studies proposing it for clinical decision support, report six items. First, the policy's benefit over the better uniform rule, evaluated on
held-out patients, separately from its benefit over observed care. Second, estimates with
intervals combined over several random divisions of the data, rather than a single division
or a single verdict. Third, the smallest benefit the evaluation could detect, and the share
of patients whose treatment the policy changed. Fourth, agreement between learning methods
among the patients whose treatment either method would change, because overall agreement
can hide large disagreement \cite{Marx2020Multiplicity}. Fifth, whether eligibility,
treatment assignment and the start of follow-up are aligned in time. Sixth, before any
benefit is interpreted, how completely treatment was recorded, including whether orders
have matching administration records, and how many patients were lost before follow-up.

\subsection{Limitations}

Several features of the study define the scope of its conclusions. The 21 analyses come
from one project, address one-time choices with predictors summarized before eligibility,
and use two US databases. The counts of demonstrated
benefits are descriptive: they are not adjusted for the number of analyses and are not a
test of whether the two benefits differ. The evaluation reliably detects personalization benefits of several points; confirming smaller
personalization benefits will require larger or randomized data (Supplementary
Section~S5). The 95\% bounds assume that the interval from each repetition is valid,
which rests on the usual assumptions of observational analyses, including no unmeasured
confounding.

\section{Conclusion}

None of the 21 analyses demonstrated a personalization benefit beyond the uniform choice, and in the six retained designs the evaluation ruled out personalization benefits larger than 1.1 to 3.5 points. The same evaluation demonstrated a known 4.49-point benefit in every joke-rating trial, and the design review showed how treatment records and the timing of follow-up shape apparent uniform-rule benefits. Reporting both benefits on held-out patients, together with the smallest benefit the evaluation could detect, helps distinguish the personalization benefit from the uniform-rule benefit.

\section*{Acknowledgements and use of artificial intelligence}
Large language models (Claude Opus 5.5, GPT Astra 6 and Microsoft Copilot) assisted with
code, analysis-plan review and manuscript drafting. No patient-level data were shared with
these tools. The authors reviewed all outputs and take full responsibility for the content.
\section*{Data and code availability}
We used MIMIC-IV version 3.1 and eICU-CRD version 2.0, which require credentialed access
through PhysioNet and are not redistributed. IST data are available from Edinburgh
DataShare (doi:10.7488/ds/104). The cohort extraction code (SQL and Python), the evaluation
pipeline, the joke-rating simulation and all aggregate results are available on Zenodo
(doi:10.5281/zenodo.25505244).


\begin{thebibliography}{99}

\bibitem{Komorowski2018} Komorowski M, Celi LA, Badawi O, Gordon AC, Faisal AA. The Artificial Intelligence Clinician learns optimal treatment strategies for sepsis in intensive care. \emph{Nat Med}. 2018;24(11):1716--1720.
\bibitem{Otten2024RL} Otten M, Jagesar AR, Dam TA, et al. Does reinforcement learning improve outcomes for critically ill patients? A systematic review and level-of-readiness assessment. \emph{Crit Care Med}. 2024;52(2):e79--e88.
\bibitem{GailSimon1985} Gail M, Simon R. Testing for qualitative interactions between treatment effects and patient subsets. \emph{Biometrics}. 1985;41(2):361--372.
\bibitem{Basu2007EVIC} Basu A, Meltzer D. Value of information on preference heterogeneity and individualized care. \emph{Med Decis Making}. 2007;27(2):112--127.
\bibitem{Hernan2016Immortal} Hern\'an MA, Sauer BC, Hern\'andez-D\'{\i}az S, Platt R, Shrier I. Specifying a target trial prevents immortal time bias and other self-inflicted injuries in observational analyses. \emph{J Clin Epidemiol}. 2016;79:70--75.
\bibitem{Robins1994AIPW} Robins JM, Rotnitzky A, Zhao LP. Estimation of regression coefficients when some regressors are not always observed. \emph{J Am Stat Assoc}. 1994;89(427):846--866.
\bibitem{Dudik2011} Dud{\'\i}k M, Langford J, Li L. Doubly robust policy evaluation and learning. In: \emph{Proceedings of the 28th International Conference on Machine Learning}; 2011:1097--1104.
\bibitem{AtheyWager2021} Athey S, Wager S. Policy learning with observational data. \emph{Econometrica}. 2021;89(1):133--161.
\bibitem{ImaiLi2023} Imai K, Li ML. Experimental evaluation of individualized treatment rules. \emph{J Am Stat Assoc}. 2023;118(541):242--256.
\bibitem{LiBrunskill2026} Li Z, Brunskill E. A statistical test for the benefits of personalizing interventions. \emph{Science}. 2026;393(6807):eaeb9506.
\bibitem{Gottesman2018} Gottesman O, Johansson F, Komorowski M, et al. Guidelines for reinforcement learning in healthcare. \emph{Nat Med}. 2019;25(1):16--18.
\bibitem{Jeter2021} Jeter R, Josef C, Shashikumar S, Nemati S. Does the ``Artificial Intelligence Clinician'' learn optimal treatment strategies for sepsis in intensive care? arXiv:1902.03271. 2019.
\bibitem{Luo2024Position} Luo Z, Pan Y, Watkinson P, Zhu T. Position: reinforcement learning in dynamic treatment regimes needs critical reexamination. In: \emph{Proceedings of the 41st International Conference on Machine Learning}. PMLR. 2024;235:33432--33465.
\bibitem{Hernan2016TargetTrial} Hern\'an MA, Robins JM. Using big data to emulate a target trial when a randomized trial is not available. \emph{Am J Epidemiol}. 2016;183(8):758--764.
\bibitem{Cashin2025TARGET} Cashin AG, Hansford HJ, Hern\'an MA, et al. Transparent reporting of observational studies emulating a target trial---the TARGET statement. \emph{JAMA}. 2025;334(12):1084--1093.
\bibitem{Johnson2023MIMICIV} Johnson AEW, Bulgarelli L, Shen L, et al. MIMIC-IV, a freely accessible electronic health record dataset. \emph{Sci Data}. 2023;10:1.
\bibitem{Johnson2024MIMICIVdata} Johnson A, Bulgarelli L, Pollard T, et al. MIMIC-IV (version 3.1). \emph{PhysioNet}. 2024. doi:10.13026/kpb9-mt58.
\bibitem{Pollard2026PhysioNet} Pollard T, Moody BE, Lehman L, et al. PhysioNet as a global platform for biomedical research. \emph{Nat Health}. 2026. doi:10.1038/s44360-026-00096-z.
\bibitem{Pollard2018eICU} Pollard TJ, Johnson AEW, Raffa JD, Celi LA, Mark RG, Badawi O. The eICU Collaborative Research Database, a freely available multi-center database for critical care research. \emph{Sci Data}. 2018;5:180178.
\bibitem{Pollard2019eICUdata} Pollard T, Johnson A, Raffa J, et al. eICU Collaborative Research Database (version 2.0). \emph{PhysioNet}. 2019. doi:10.13026/C2WM1R.
\bibitem{Kunzel2019} K\"unzel SR, Sekhon JS, Bickel PJ, Yu B. Metalearners for estimating heterogeneous treatment effects. \emph{Proc Natl Acad Sci USA}. 2019;116(10):4156--4165.
\bibitem{Laroche2019SPIBB} Laroche R, Trichelair P, Tachet des Combes R. Safe policy improvement with baseline bootstrapping. In: \emph{Proceedings of the 36th International Conference on Machine Learning}. PMLR. 2019;97:3652--3661.
\bibitem{Crump2009Overlap} Crump RK, Hotz VJ, Imbens GW, Mitnik OA. Dealing with limited overlap in estimation of average treatment effects. \emph{Biometrika}. 2009;96(1):187--199.
\bibitem{Goldberg2001Eigentaste} Goldberg K, Roeder T, Gupta D, Perkins C. Eigentaste: a constant time collaborative filtering algorithm. \emph{Inf Retr}. 2001;4(2):133--151.
\bibitem{Maringe2020CCW} Maringe C, Benitez Majano S, Exarchakou A, et al. Reflection on modern methods: trial emulation in the presence of immortal-time bias. Assessing the benefit of major surgery for elderly lung cancer patients using observational data. \emph{Int J Epidemiol}. 2020;49(5):1719--1729.
\bibitem{Lee2026EHRQuality} Lee YA, Lu Y, Morris EJ, et al. Assessing the quality of electronic health record data and the claims linked data for target trial emulation studies. \emph{JAMIA Open}. 2026;9(3):ooag102.
\bibitem{Qian2023ACORN} Qian ET, Casey JD, Wright A, et al. Cefepime vs piperacillin-tazobactam in adults hospitalized with acute infection: the ACORN randomized clinical trial. \emph{JAMA}. 2023;330(16):1557--1567.
\bibitem{Hughes2021MENDS2} Hughes CG, Mailloux PT, Devlin JW, et al. Dexmedetomidine or propofol for sedation in mechanically ventilated adults with sepsis. \emph{N Engl J Med}. 2021;384(15):1424--1436.
\bibitem{Young2020PEPTIC} PEPTIC Investigators; Young PJ, Bagshaw SM, Forbes AB, et al. Effect of stress ulcer prophylaxis with proton pump inhibitors vs histamine-2 receptor blockers on in-hospital mortality among ICU patients receiving invasive mechanical ventilation: the PEPTIC randomized clinical trial. \emph{JAMA}. 2020;323(7):616--626.
\bibitem{Kennedy2023DR} Kennedy EH. Towards optimal doubly robust estimation of heterogeneous causal effects. \emph{Electron J Stat}. 2023;17(2):3008--3049.
\bibitem{Chernozhukov2018DML} Chernozhukov V, Chetverikov D, Demirer M, et al. Double/debiased machine learning for treatment and structural parameters. \emph{Econom J}. 2018;21(1):C1--C68.
\bibitem{IST1997} International Stroke Trial Collaborative Group. The International Stroke Trial (IST): a randomised trial of aspirin, subcutaneous heparin, both, or neither among 19\,435 patients with acute ischaemic stroke. \emph{Lancet}. 1997;349(9065):1569--1581.
\bibitem{Sandercock2011ISTdb} Sandercock PAG, Niewada M, Cz{\l}onkowska A, International Stroke Trial Collaborative Group. The International Stroke Trial database. \emph{Trials}. 2011;12:101.
\bibitem{Gentzel2021OSRCT} Gentzel AM, Pruthi P, Jensen D. How and why to use experimental data to evaluate methods for observational causal inference. In: \emph{Proceedings of the 38th International Conference on Machine Learning}. PMLR. 2021;139:3660--3671.
\bibitem{Brookes2004Subgroup} Brookes ST, Whitely E, Egger M, Smith GD, Mulheran PA, Peters TJ. Subgroup analyses in randomized trials: risks of subgroup-specific analyses; power and sample size for the interaction test. \emph{J Clin Epidemiol}. 2004;57(3):229--236.
\bibitem{Hebert1999TRICC} H\'ebert PC, Wells G, Blajchman MA, et al. A multicenter, randomized, controlled clinical trial of transfusion requirements in critical care. \emph{N Engl J Med}. 1999;340(6):409--417.
\bibitem{DeBacker2010SOAP} De Backer D, Biston P, Devriendt J, et al. Comparison of dopamine and norepinephrine in the treatment of shock. \emph{N Engl J Med}. 2010;362(9):779--789.
\bibitem{NICESUGAR2009} NICE-SUGAR Study Investigators. Intensive versus conventional glucose control in critically ill patients. \emph{N Engl J Med}. 2009;360(13):1283--1297.
\bibitem{Evans2021SSC} Evans L, Rhodes A, Alhazzani W, et al. Surviving Sepsis Campaign: international guidelines for management of sepsis and septic shock 2021. \emph{Intensive Care Med}. 2021;47(11):1181--1247.
\bibitem{Zhang2026Vaso} Zhang Y, Han M, Liu X, Chen G, Zhang L. Severity-stratified vasopressor-escalation strategies in septic shock: a cross-fitted doubly robust analysis with external replication. \emph{Front Pharmacol}. 2026;17:1876555.
\bibitem{Buell2024Oxygen} Buell KG, Spicer AB, Casey JD, et al. Individualized treatment effects of oxygen targets in mechanically ventilated critically ill adults. \emph{JAMA}. 2024;331(14):1195--1204.
\bibitem{Marx2020Multiplicity} Marx C, Calmon F, Ustun B. Predictive multiplicity in classification. In: \emph{Proceedings of the 37th International Conference on Machine Learning}. PMLR. 2020;119:6765--6774.
\end{thebibliography}
\end{document}